\documentclass[10pt,prx,twocolumn,english,groupedaddress,floatfix, nolongbibliography]{revtex4-2} %
\usepackage{amsmath, amssymb, amscd, amsthm, amsfonts, amscd, dsfont, mathtools, wasysym, amsthm}
\usepackage{graphicx}
\usepackage{comment}
\usepackage{wrapfig}
\usepackage[dvipsnames]{xcolor}
\definecolor{cobalt}{rgb}{0.0, 0.28, 0.67}
\usepackage{hyperref}
\usepackage{cleveref}
\hypersetup{
    colorlinks = true,
    linkcolor = cobalt,%
    citecolor = BrickRed,%
    urlcolor = Blue}
\newtheorem{theorem}{Theorem}

\usepackage{booktabs}
\usepackage{array}
\usepackage[normalem]{ulem}

\usepackage{enumitem}
\newlist{todolist}{itemize}{2}
\setlist[todolist]{label=$\square$}

\usepackage[toc,page]{appendix}

\usepackage{pifont}

\theoremstyle{definition}

\DeclarePairedDelimiter\ket{|}{\rangle} %
\DeclarePairedDelimiter\bra{\langle}{|}
\newcommand{\braket}[2]{\langle #1 | #2 \rangle}
\newcommand{\ketbra}[2]{| #1 \rangle \langle #2 | }

\DeclareMathOperator{\Tr}{Tr}

\DeclareMathOperator{\id}{\mathds{1}}

\usepackage{tikz}

\begin{document}

\title{
Mixed-state Quantum Topological Order without Topological Entanglement}
 
\author{Mircea Bejan}
\affiliation{\mbox{Rudolf Peierls Centre for Theoretical Physics, Clarendon Laboratory, Parks Road, Oxford OX1 3PU, UK}}

\author{Curt von Keyserlingk}
 \affiliation{\mbox{Rudolf Peierls Centre for Theoretical Physics, Clarendon Laboratory, Parks Road, Oxford OX1 3PU, UK}}

\date{December 2026}
 
\begin{abstract}
Topological entanglement entropy (TEE) is an example of a topological entanglement marker: A combination of subsystem von Neumann entropies constructed to capture an aspect of long-range entanglement (LRE), and to vanish when it is absent. TEE captures the LRE of many ground state topological phases, but it does not reliably diagnose LRE for mixed states. To this end, topological entanglement of formation, the so-called co(QCMI), and topological squashed entanglement are three markers proposed to quantify mixed-state topological order; however, an optimization problem in their definitions makes their calculation a formidable task. Here, we show that all three of these measures are zero for a class of provably LRE mixed-state topological orders, specifically 2D systems with strong self-anomalous (fermionic) one-form symmetries, including the recently introduced fermion-decohered toric code. These results highlight that previously proposed topological entanglement markers fail to diagnose an intrinsically-mixed topological phase, opening the door for exploring new entanglement diagnostics. 
\end{abstract}
 
\maketitle

Topological orders (TOs) are phases of matter lying beyond Landau's symmetry-breaking paradigm~\cite{wen_colloquium_2017}. This order is seen in quantum spin liquids~\cite{PhysRevB.40.7387, Kitaev_2006} and quantum Hall systems~\cite{PhysRevLett.50.1395,Wen1990}, and is used by quantum error-correcting codes~\cite{Kitaev1997,Bravyi1998,dennis_topological_2002} that may enable fault-tolerant quantum computation~\cite{
Bartolomei2020,Satzinger2021,Semeghini2021,Nakamura2020,Krinner2022,GoogleQuantumAI2023,Bluvstein2024,GoogleQuantumAI2025,Bluvstein2026}. TOs lack local order parameters, and they always possess long-range entanglement (LRE) and emergent fractionalized excitations such as anyons. Experimentally, TO dates back to the observation of the quantum Hall effect~\cite{PhysRevLett.48.1559}, while recent efforts have also realized TO on quantum processors~\cite{
Bartolomei2020,Satzinger2021,Semeghini2021,Nakamura2020,Krinner2022,GoogleQuantumAI2023,Bluvstein2024,GoogleQuantumAI2025,Bluvstein2026}.

Current quantum devices cannot be fully isolated from noise, such as decoherence or coupling to thermal baths, inevitably leading to mixed (e.g., thermal) states. Consequently, classifying mixed-state phases of matter~has emerged as a prominent research direction~\cite{Hasting2011, Coser2019, rakovszky_defining_2024, sang_mixed-state_2024,3bpt-f9pd, 1kr5-jlcb}. The concepts of symmetries, symmetry-breaking, and TO have been extended to chart mixed-state phases~\cite{PRXQuantum.4.030317,PRXQuantum.5.020343, 6f98-tvb8,  sala_spontaneous_2024, PhysRevX.15.021062,lessa_strong--weak_2025, msp1, msp2, msp4}: unlike ground states, mixed states can have two types of symmetries (strong and weak), and there exist mixed-state TOs without pure-state counterparts~\cite{PRXQuantum.6.010314, sohal_noisy_2025, ellison_toward_2025}.

Topological entanglement (TE) is a key diagnostic believed to characterize TO. We will refer to a TE marker as a combination of von Neumann entropies designed to identify an aspect of LRE, and to vanish when it is absent.  TE entropy (TEE) is the most well known such quantity, and a celebrated measure of LRE for ground-state phases. It is closely tied to the underlying universal anyon theory~\cite{KitaevPreskill,LevinWen,boundTEE1,boundTEE2}. However, TEE can fail as a marker for mixed states, as it can be nonzero for some states possessing only classical correlations. 
TE negativity is a measure of mixed-state TE~\cite{PhysRevA.88.042318,PhysRevA.88.042319,TEN1,TEN2}, often accessible to compute, though its connection to a universal anyon theory remains unclear (see, however, Ref.~\cite{cai2026entanglementnegativitydecoheredtopological}).

Alternative TE markers have been proposed for mixed-state TOs. Here, we focus on three such generalizations: topological entanglement of formation (TEF)~\cite{lessa2025higherformanomalylongrangeentanglement}, co(QCMI)~\cite{coQCMI}, and topological squashed entanglement (TSQE)~\cite{das2026hystereticsquashedentanglementmanybody, tsqe2}. Calculating these markers is a formidable task because it requires optimizing over decompositions or extensions of the density matrix.

In this work, we overcome this challenge for models with intrinsically mixed TO, exemplified by the two-dimensional fermion-decohered toric code (FDTC)~\cite{PRXQuantum.6.010314}, which possesses an anomalous fermionic one-form symmetry and concomitant LRE \cite{yoshidaPRX}. Our main results (Theorems~\ref{thm:TEF}--\ref{thm:TSQE}) show that TEF, co(QCMI), and TSQE vanish for the FDTC, despite it possessing a robust LRE. We establish these results by constructing explicit state decompositions that saturate a fundamental lower bound.
\begin{figure}[tp]
    \centering
    \includegraphics[width=\linewidth]{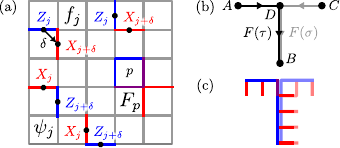}
    \caption{(a): Fermion-decohered toric code (FDTC) with plaquette operators $F_p$, and qubits (black dots) on the edges of the graph. $F_p$ are fermion loops constructed from fermion string operators $f_j$, where $f_j$ depends on a shift $\delta = (\tfrac{1}{2}, - \tfrac{1}{2})$. This model can be obtained by maximally decohering certain ground states of the toric code with the fermion string operators $\psi_j$ of opposite shift $-\delta$. Pauli $X, Y,$ and $Z$ operators are red, purple,~and~blue. (b) and (c): Fermionic T-junction identity. (b): String operators $F(\tau)$ and $F(\sigma)$ for directed paths $\tau$ (black) and $\sigma$ (grey), passing through points $A,B, C$, and $D$, satisfy the identity $F(\tau)F(\sigma) = e^{i\theta} F(\sigma) F(\tau)$, with $e^{i\theta} = -1$ revealing the fermion self-statistics. (c): String operators $F(\tau)$ (solid) and $F(\sigma)$ (shaded) for the FDTC.
}
    \label{fig:models}
    \vspace{-1em}
\end{figure}

Our results underline that current mixed-state TE measures, which are constructed to filter out contributions from classical correlations and capture universal features, are not sensitive to some forms of mixed-state topological order. This motivates exploring more refined mixed-state TE markers.

\textbf{\textit{Physical setup}}---We consider mixed states of $n$ qubits on a 2D translation-invariant lattice. The FDTC state is defined via plaquette operators $F_p$ as
\begin{align}
    \rho_f = \frac{1}{2^n} \prod_p (\id + F_p), \label{eq:rho}
\end{align} where each $F_p$ is a product of a toric code plaquette and vertex operator [see Fig.~\ref{fig:models}(a)]. Since the product over all plaquettes is $\prod_p F_p = \id$, we restrict the product in Eq.~\eqref{eq:rho} to independent $F_p$. The FDTC state can be thought of as a zero-temperature Gibbs state of a commuting projectors Hamiltonian $H_F = - \sum_p F_p$, or equivalently the maximally-mixed logical state of a subsystem stabilizer code~\cite{Suchara2011Subsystem, Ellison2023paulitopological}. Our results are independent of boundary conditions; hence, we focus on a torus tessellated by the~2D~lattice.

The toric code has anyons $1,e,m,f$, where $f=em$ obeys fermionic self-statistics, while the bosons $e$ and $m$ are the vertex and plaquette defects, respectively. The  $F_p$ operators correspond to moving $f$ anyons in closed loops [Fig.~\ref{fig:models}(a)]. We can create pairs of anyons, or equivalently transport an anyon using the following procedure. For any oriented open path $\tau$ between two lattice vertices  $\tau_0$ and $\tau_1$, we define the unitary string operators $F(\tau) = \prod_{j \in \tau} f_j$ for qubits $j$ along the path and local operators $f_j$ [Fig.~\ref{fig:models}(a), (c)], such that if two paths $\tau$ and $\sigma$ have the same end points and $\tau \sigma$ is a contractible loop, then $F(\tau) F(\sigma) = \prod_{p \in R :\ \partial R = \tau\sigma} F_p$ for a simply connected region $R$ with boundary $\partial R$. Since $F(\tau) F^\dagger(\tau) = \id$ by definition, we associate $F(\tau)$ with transporting an anyon between the string's end points $\tau_0 \to \tau_1$, and vice versa for $F^\dagger(\tau)$. These operators obey the T-junction identity~\footnote{Denoting the string operators $f_1 = F(A \to D), f_2 = F(D\to B),$ and $f_3 = F(C \to D)$, cf. Fig.~\ref{fig:models}(b) and (c), the T-junction identity is equivalent to $f_1^\dagger f_2^\dagger f_3^\dagger f_1 f_2 f_3 = e^{i \theta}$ with $e^{i \theta} = -1$ as originally formulated in Ref.~\cite{PhysRevB.67.245316}.}, as shown in Fig.~\ref{fig:models}(b) and (c), and Ref.~\cite{PhysRevB.67.245316}, \begin{align}
    F(\tau) F(\sigma) = e^{i\theta}F(\sigma)F(\tau), \ {\rm with} \ e^{i\theta} = -1 \label{eq:Tjunc},
\end{align}
with the $-1$ phase indicating the fermionic nature of the corresponding anyons. 

 The FDTC state can arise from the maximally mixed logical state of the toric code by  incoherently proliferating fermions $f = e\times m$~\cite{PRXQuantum.6.010314}. 
 To proliferate fermions uniformly, one has to fix a framing between the pairs $e$ and $m$ anyons that fuse to an $f$. We choose the framing for the decoherence as shown by the $\psi_j$ operators in Fig.~\ref{fig:models}(a), which yields the fermion loops $F_p$ of the opposite framing. 
 Specifically, one applies a maximum decoherence channel ${\cal E}_j (\cdot)= \tfrac{1}{2} [(\cdot) + \psi_j (\cdot) \psi_j^\dagger ]$ on each edge $j$ of the toric code, with $\psi_j = X_j Z_{j + \delta}$ for $\delta = (\tfrac{1}{2},-\tfrac{1}{2})$. We stress that the framing of the decohered fermion strings $\psi_j$ is distinct from that of the emergent fermions $f_j = Z_j X_{j+\delta}$.

\textbf{\textit{Strong anomalous symmetry, LRE, and TO}}---The mixed states in Eq.~\eqref{eq:rho} have $F_p$ operators as strong anomalous one-form (loop) symmetries $F(\tau)  \rho_f = \rho_f$ for any contractible closed path $\tau$;  in particular, $F_p\rho_f = \rho_f$ for the FDTC state. We say this symmetry is self-anomalous: the opened strong operators obey a fermionic T-junction relation [Eq.~\eqref{eq:Tjunc}] despite the fact that the underlying Hilbert space is bosonic rather than fermionic.  

Note that any (potentially mixed) state $\varphi$ with $\{F_p\}$ as strong symmetries lives in convex space of states
spanned by the ground states of $H_F$. While not guaranteed, some of the states in this space have weak symmetries too. For example, the unitary operators $W_e$ and $W_m$ corresponding to closed $e$- and $m$-anyon loops are weak symmetries of the FDTC:  $W_e \rho_f W_e = W_m \rho_f W_m= \rho_f$ since $[W_e, F_p] = [W_m, F_p] = 0$. Moreover, the strong fermionic symmetry string operator $F(\tau)$ has a mutual braiding anomaly with these $e$ and $m$ weak symmetry generators. These braiding anomalies will be used in our~proofs.  %

Mixed states with a strong self-anomalous one-form symmetry have been shown to be long-range entangled. According to the definition of Ref.~\cite{Hasting2011}, a mixed state is LRE if it is \textit{not} a convex sum of pure SRE states, i.e., $\rho_{\rm LRE} \neq  \sum_i p_i  \ket{{\rm SRE}_i}\bra{{\rm SRE}_i}$, with $p_i > 0$, $\sum_i p_i =1$, and $\ket{{\rm SRE}_i} = U_i \ket{0}^{\otimes n}$ for low-depth local unitary circuits~$U_i$. This definition can be refined to filter out long-range classical correlations by using low-depth stochastic local channels ${\cal E}_{\rm SLC} = \sum_i p_i {\cal E}_{i, {\rm LC}}$ for low-depth local channel circuits ${\cal E}_{i, {\rm LC}}$~\cite{lessa2025higherformanomalylongrangeentanglement}, and thus define mixed-LRE states via $\rho_{\rm LRE} \neq {\cal E}_{\rm SLC}(\ket{0}\bra{0}^{\otimes n})$. This definition, in contrast to the using a single local channel, diagnoses the classical ferromagnet $\rho_{\rm cl} = \tfrac{1}{2} (\ket{0}\bra{0}^{\otimes n} + \ket{1}\bra{1}^{\otimes n})$ as having no LRE. Coming back to the FDTC, Refs.~\cite{PRXQuantum.6.010314, yoshidaPRX} showed that $\rho_f$ is LRE according to the definition of Ref.~\cite{Hasting2011}, whereas Ref.~\cite{lessa2025higherformanomalylongrangeentanglement} extended this to the second LRE definition and also proved that $\rho_f$ cannot be obtained from a 2-separable state using a stochastic local channel $\rho_f \neq {\cal E}_{\rm SLC} (\rho_{\rm 2-sep})$; for a bipartition of the system into subsystems $A$ and~$B$, $\rho_{\rm 2-sep} = \sum_k p_k \rho^A_k \otimes \rho^B_k$.  Altogether, this highlights that strong self-anomalous symmetries imply~LRE.

The FDTC state is topologically ordered because it enjoys an anomalous strong symmetry. It is also robust and stable to weak local noise~\cite{PRXQuantum.6.010314, sohal_noisy_2025, ellison_toward_2025}. For example, it retains TO under single-qubit $Z$-decoherence below a critical strength $p^{z}_{\mathrm{c}} \approx 0.109$~\cite{PRXQuantum.6.010314, rakovszky2026dressedhigherformsymmetriesmixed}. This TO is intrinsically mixed because the associated anyon theory $\{1,f\}$ is nonmodular: the fermion $f$ braids trivially with every anyon in the theory. Crucially, $\{1,f\}$ is already the minimal anyon theory, which is invariant under two-way connectivity by quasilocal quantum channels~\cite{ellison_toward_2025}; under the standard modularity assumption for gapped bosonic (qubit) ground-state TO, this rules out any pure gapped bosonic ground-state representative of~this~phase.

\begin{figure}[tp]
    \centering
    \includegraphics[width=0.4\linewidth]{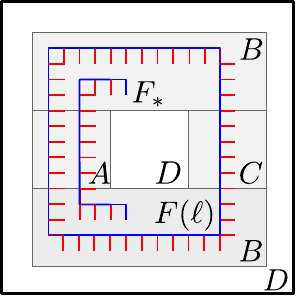}
    \caption{Subsystems $A, B, C$, and $D$ used to extract topological entanglement for the fermion-decohered toric code. The decorated fermion string operator $F_*$ and the topologically nontrivial, for the annulus $ABC$, loop operator $F(\ell)$ are used to calculate the topological entanglement of formation. Pauli $X, Y,$ and $Z$ are shown as red, purple, and blue edges.}
    \label{fig:LWs}
    \vspace{-1em}
\end{figure}

\textit{\textbf{Quantifying mixed-state topological entanglement}}---Topological entanglement entropy is a subleading contribution $\gamma$ to the von Neumann entropy~\cite{KitaevPreskill, LevinWen}
\begin{align}
    S(A) \sim c|\partial A| - \gamma  + \dots \label{eq:TEEdef}
\end{align}of a subsystem $A$ with $S(A) = -\Tr [\rho_A \log \rho_A]$, which generally vanishes for topologically trivial (SRE) states and is non-zero for LRE states~\footnote{Note that a positive TEE minimized over local unitaries implies only LRE but not TO, as exemplified by a Greenberger–Horne–Zeilinger (GHZ) state $\ket{{\rm GHZ}}_{ABC} = \tfrac{\ket{0 \cdots 0} + \ket{1\cdots 1}}{\sqrt{2}}$ on a ring.}. While TEE can be extracted in multiple ways, the Levin-Wen  scheme [Fig.~\ref{fig:LWs}] is insightful since it recasts TEE via a quantum conditional mutual information (QCMI)~\cite{LevinWen} 
\begin{align}
    \gamma(\rho)= \frac{1}{2}I(A:C|B)_\rho \geq 0, \label{eq:TEEqcmi}
\end{align}with $I(A:C|B)_\rho = S(AB) + S(BC)- S(B) - S(ABC)$, which is non-negative by strong subadditivity~\cite{strongSubadd}. 
Remarkably, for 2D pure states, the Levin-Wen TEE has a universal lower bound based on the underlying anyon theory $\gamma \geq \log {\cal D}$~\cite{boundTEE1, boundTEE2}, where ${\cal D} = \sqrt{\sum_a d^2_a}$ is the total quantum dimension with anyon-$a$ dimension~$d_a$. 
This bound has been extended to mixed states with strong and weak one-form symmetries with anomalous mutual braiding $\gamma \geq \tfrac{1}{2}\log r$, where $r$ is the rank of the $S$ matrix with entries $S_{ab}$ given by the mutual braiding phase between a strong $a$ and a weak $b$ anyon~\cite{lessa2025higherformanomalylongrangeentanglement}.
However, for mixed states, TEE can suffer from classical contributions~\cite{PhysRevB.76.174416}: for example, it can be positive for separable states, as shown by the classical loop gas $\rho_Z \propto \sum_{\ell} Z({\ell})$ with $Z({\ell}) = \prod_{j \in \ell} Z_j$ for Pauli $Z_j$ and contractible loops~$\ell$. Hence, TE markers amenable to mixed states are~needed.

The topological entanglement of formation was defined as a convex-roof extension of TEE~\cite{lessa2025higherformanomalylongrangeentanglement}
\begin{align}
     \gamma_{\rm F} (\rho) \coloneqq \frac{1}{2} \underset{\{p_i, \rho_i\}}{\min} \sum_i p_i I(A:C\vert B)_{\rho_i}, \label{eq:TEF}
\end{align}where the minimum is over convex sum decompositions via possibly mixed states $\rho = \sum_i p_i \rho_i$ with $p_i \geq0$, $\sum_i p_i=1$. TEF is a topological analog of the bipartite entanglement of formation~\cite{bennett_mixed-state_1996}.
A closely related convex-roof extension previously appeared in Ref.~\cite{coQCMI} 
\begin{align}
    {\rm co(QCMI)} (\rho) \coloneqq \frac{1}{2} {\min} \sum_i p_i I(A:C\vert B)_{\ket{\psi_i}}, \label{eq:coQCMI}
\end{align}which instead minimizes only over pure state decompositions $\rho = \sum_i p_i \ket{\psi_i}\bra{\psi_i}$ with $p_i \geq0$, $\sum_i p_i=1$~\footnote{By definition, since TEF is minimized over a larger set of states, ${\rm co(QCMI)} (\rho) \geq \gamma_{\rm F} (\rho)$.}. 

TEF and co(QCMI) not only inherit many desirable properties from TEE (e.g., subadditivity), but they can also filter out classical correlations. For example, since the classical loop gas $\rho_Z = \sum_z p_z \ketbra{z}{z} \propto \sum_{\ell} Z({\ell}) $ is diagonal in the $Z$ product state basis with $\gamma(\ket{z}) = 0$, it has $\gamma_{\rm F} (\rho_Z)  = {\rm co(QCMI)} (\rho_Z)=0$.
Moreover, for 2D systems with multiple strong one-form symmetries with anomalous mutual braiding (e.g., states in the logical subspace of the toric code), Ref.~\cite{lessa2025higherformanomalylongrangeentanglement} extended the TEE bound to a bound on TEF $\gamma_{\rm F} \geq \tfrac{1}{2}\log r$.
However, if the only strong one-form symmetries are self-anomalous, corresponding to transparent anyons, as in Eq.~\eqref{eq:rho}, TEF has no known universal lower bound. To this end, we will calculate~$\gamma_{\rm F}(\rho_f)$.

Lastly, we examine a less well-known attempt to capture entanglement in open systems, the so-called ``hysteretic squashed entanglement'' introduced in Ref.~\cite{das2026hystereticsquashedentanglementmanybody}
\begin{align}
    \gamma_{\rm sq}(A:C|B)_\rho \coloneqq \frac{1}{2} \ \underset{\Psi_{SE}}{\min} \  I(A:C|BE)_\Psi \label{eq:TSQE}.
\end{align}The minimum is taken over all possible state extensions $\Psi_{SE}$ of $\rho_S$ satisfying $\Tr_E \Psi_{SE} = \rho_S$ for the system $S = ABCD$.  We calculate this quantity for the Levin-Wen partition, where we refer to it as the topological squashed entanglement; it can be thought of as a topological generalization of the bipartite squashed entanglement~\cite{christandl_squashed_2004}.
TSQE inherits positivity from the QCMI $\gamma_{\rm sq} \geq 0$, and Ref.~\cite{das2026hystereticsquashedentanglementmanybody} showed that it is upper bounded by the co(QCMI), i.e., $\gamma_{\rm sq}(\rho) \leq {\rm co(QCMI)}(\rho)$. We prove in the End Matter that \begin{align}
    0 \leq \gamma_{\rm sq}(\rho) \leq \gamma_{\rm F}(\rho). \label{eq:TSQE<TEF}
\end{align}

Note that, when applied to topological gapped ground states $\ket{\psi}$, our three measures of TE reduce to the TEE $\gamma(\ket{\psi})$ because there exists a unique nontrivial ($p_i \neq 0$) convex decomposition of a pure state, and extensions of pure states are trivial $\Psi_{SE} = \ketbra{\psi}{\psi}_S \otimes \Psi_E$.

\textbf{\textit{Vanishing TEF, co(QCMI), and TSQE}}---Calculating and establishing bounds on TEF [Eq.~\eqref{eq:TEF}], co(QCMI) [Eq.~\eqref{eq:coQCMI}], and TSQE [Eq.~\eqref{eq:TSQE}] seems a difficult task due to the optimization over decompositions and extensions, respectively. Nevertheless, we next prove that TEF, co(QCMI), and TSQE vanish for FDTC, despite the state possessing LRE. 
Our main results are the following theorems, which we next prove and discuss.
\begin{theorem} {\label{thm:TEF}}
The topological entanglement of formation $\gamma_{\rm F}$ [Eq.~\eqref{eq:TEF}] of the fermion-decohered toric code state $\rho_f$ [Eq.~\eqref{eq:rho}] vanishes $\gamma_{\rm F} (\rho_f) = 0.$
\end{theorem}

\begin{proof}
    We consider an explicit decomposition $\rho_f = \sum_i p_i \rho_i$ such that each state $\rho_i$ has a vanishing TEE $\gamma(\rho_i)=0$. For each Levin-Wen partition of the system $S$ into subsystems $A, B, C$, and $D$ [Fig.~\ref{fig:LWs}], these are \begin{align}
        \rho_i = 2^{-n} \prod_p (\id + F_p) [ \id + (-1)^i F_*] \label{eq:rhoi}
    \end{align}for $i=0,1$ and an operator $F_*$ supported on both subsystems $A$ and $B$, and mutually commuting with and independent of all plaquette operators $[F_*, F_p]=0 \ \forall p$.
    We thus have $\rho_f = (\rho_0 + \rho_1)/2$. 

    The $F_*$ operators for the fermion-decohered toric code model are shown in Fig.~\ref{fig:LWs}. These operators correspond to a fermion string connecting the two spatially separated parts $B_0$ and $B_1$ of subsystem $B$ through subsystem $A$, possibly with some decorations at the endpoints to ensure that $F_*$ commutes with all plaquette operators. In equations, we have
    \begin{align}
        F_* (\tau) = f_* (\tau_0) \Big( \prod_{j \in \tau} f_j \Big) f_*(\tau_1) \label{eq:F*}
    \end{align}for a path $\tau$ from $B_0$ to $A$ to $B_1$ with end points $\tau_0 \in B_0, \tau_1 \in B_1$, and two-qubit decoration operators $f_*(\tau_{0,1})$~[Fig.~\ref{fig:LWs}].

    It remains to show that $\gamma(\rho_i)=0.$ We explicitly compute this using that the reduced density matrices $\rho_{i,X}$ [Eq.~\eqref{eq:rhoi}] for a subsystem $X$ are mixed stabilizer states~\footnote{The fact that the $F_p$ and $F_*$ in Eq.~\eqref{eq:rhoi} are Pauli operators is not crucial. A similar calculation holds for non-Pauli Hermitian operators as long as they have the same commutation relations, for example for $\tilde{F}_p = U F_p U^\dagger$ and $\ \tilde{F}_* = U F_* U^\dagger$ for some low-depth local unitary $U$.}. The von Neumann entropy is thus $S(\rho_{i,X}) = (|X| - n_{i,X}) \log2$, where $|X|$ is the number of qubits in subsystem $X$ and $n_{i,X}$ counts the number of independent stabilizer generators of $\rho_{i,X}$. For each of the $AB, BC, B,$ and $ABC$ subsystems entering the QCMI, the generators include $F_p$ plaquette operators that are individually fully supported in the corresponding subsystem; we denote their number by $n^F_{i,X}$. Additionally, $AB$ and $BC$ each support one extra stabilizer $(-1)^iF_*$ and $(-1)^iF_*F(\ell)$, respectively, while $ABC$ supports both $(-1)^iF_*$ and $F(\ell)$; here, $F(\ell)$ is a fermion loop operator along a noncontractible loop $\ell$ within the annulus, cf. Fig.~\ref{fig:LWs}. Note that while $F_*$ could be deformed using $F(\ell)$ from $AB$ to $BC$, there does not exist any fermion loop operator that can deform it solely onto $B$. We thus find
    \begin{align}
        \gamma(\rho_i) = \frac{\log 2}{2} (- 1 - 1 +0 +2) = 0 \label{eq:TEE0}
    \end{align}for both $i=1,2$.  We used the fact that $|AB|+|BC|-|B|-|ABC| =0$ and $n^F_{i,AB} + n^F_{i,BC} - n^F_{i,B} - n^F_{i,ABC} = 0$. This completes the proof. \
\end{proof}

\begin{theorem}
    \label{thm:coQCMI}
  The $\rm co(QCMI)$ [Eq.~\eqref{eq:coQCMI}] of the fermion-decohered toric code $\rho_f$~[Eq.~\eqref{eq:rho}] vanishes ${\rm co(QCMI)}(\rho_f) = 0$. 
\end{theorem}

We prove Theorem~\ref{thm:coQCMI} in the End Matter using an argument of similar flavor to the proof of Theorem~\ref{thm:TEF}. In brief, starting from two dressed fermion string operators [Eq.~\eqref{eq:F*}], we construct a set of pure states that have the fermionic anomaly but vanishing TEE. We expect this result to extend to the broader class of systems with a strong fermionic higher-form symmetry.
\begin{theorem}
    {\label{thm:TSQE}} 
    The topological squashed entanglement $\gamma_{\rm sq}$ [Eq.~\eqref{eq:TSQE}] of the fermion-decohered toric code $\rho_f$ [Eq.~\eqref{eq:rho}] vanishes $\gamma_{\rm sq} (\rho_f) = 0.$
\end{theorem}
\begin{proof}
    Using that $\gamma_{\rm F}(\rho_f)  = 0$ from Theorem~\ref{thm:TEF} and the bound $0 \leq \gamma_{\rm sq} \leq \gamma_{\rm F}$ [Eq.~\eqref{eq:TSQE<TEF}, proved in End Matter], it follows that $\gamma_{\rm sq}(\rho_f) = 0.$
\end{proof}

A few comments are in order. First, Theorem~\ref{thm:TEF} answers an open question posed in Ref.~\cite{lessa2025higherformanomalylongrangeentanglement}, which could not rule out that the TEF of the FDTC is zero despite having both strong and weak one-form symmetries with a mutual anomaly, which only bounds the TEE $\gamma(\rho_f) \geq \tfrac{1}{2}\log2$. Indeed we find $\gamma_{\rm F}(\rho_f)$ is zero.
Moreover, Theorems~\ref{thm:TEF} and~\ref{thm:coQCMI} emphasize that decomposing $\rho_f$ in terms of gapped (pure) ground states 
may not always be optimal for co(QCMI) and TEF because, for the FDTC, such decompositions do not imply that these markers vanish, cf. Ref.~\cite{lessa2025higherformanomalylongrangeentanglement}.

This relates to our second point: the states $\rho_i$ in the convex sum decomposition $\rho_f = \sum_i p_i \rho_i$ necessarily inherit the strong symmetries of $\rho_f$; the weak symmetries may not generally transfer to $\rho_i$, as illustrated by the states in Eq.~\eqref{eq:rhoi} which do not commute with one $W_e(\ell)$ and one $W_m(\tilde{\ell})$ at each end of the path $\tau$ 
[see Fig.~\ref{fig:coQCMI} for explicit such $W_e(\ell)$]. Hence, the TEE bound of Ref.~\cite{lessa2025higherformanomalylongrangeentanglement} does not apply to $\rho_i$, which break the weak one-form symmetries $W_e(\ell)$ and $W_m(\tilde{\ell})$ that braid nontrivially with the string operators $F(\tau)$. The weak symmetry is broken because there exist contractible (dual) loops $\ell$ and ${\tilde{\ell}}$ such that $W_e(\ell) \rho_i W^\dagger_e(\ell) \neq \rho_i$ and $W_m({\tilde{\ell}}) \rho_i W^\dagger_m({\tilde{\ell}}) \neq \rho_i$.

Third, it is worth distinguishing $\rho_f$ from the classical loop state $\rho_Z \propto \sum_\ell Z(\ell)$. Although $\rho_f$ and $\rho_Z$ have nonzero TEE $\gamma = \tfrac{1}{2}\log2$ and zero TEF, co(QCMI), and TSQE, and thus no mixed-state TE, they differ in their separability: $\rho_Z = \sum_z p_z \ket{z}\bra{z}$ is fully separable, whereas $\rho_f$ is not bipartite separable. In other words, $\rho_f$ has LRE while  $\rho_Z$  does not; $\rho_Z$ has only long-range correlations. 

Finally, Theorem~\ref{thm:TEF} shows that the classical mixture of quantum Markov states---here, $\rho_i$ with $I(A:C|B)_{\rho_i}=0$---can yield a quantum non-Markov state $\rho_f$. In the End Matter, we further discuss an operational interpretation of the vanishing TSQE in terms of a quantum communication protocol, which is insecure for $\rho_f$.

\textbf{\textit{Discussion and outlook}}---We proved that some topological entanglement markers for certain mixed-state quantum topological orders are zero. Specifically, we argued that TEF [Eq.~\eqref{eq:TEF}], co(QCMI) [Eq.~\eqref{eq:coQCMI}], and TSQE [Eq.~\eqref{eq:TSQE}] vanish for the 2D FDTC, whose mixed-state TO stems from strong one-form self-anomalous symmetries. 

We focused on 2D zero-temperature Abelian TOs. In the End Matter, we also prove analogous results for the 2D fermion-decohered Kitaev honeycomb model (FDHM). It would be interesting to generalize our proofs to mixed-state TOs in higher dimensions and at finite temperature, and also consider non-Abelian TOs.

Our results contrast those on spurious TE. We refer to non-topological contributions to TE markers as spurious; for example, there exist pure SRE states with nonzero TEE~\cite{spLRE,PhysRevLett.122.140506}. Here, TE markers are instead zero for mixed-LRE states. This suggests that the minimization in the definitions from Eqs.~(\ref{eq:TEF}--\ref{eq:TSQE}) may remove spurious TE, though possibly also aspects arising from anomalies.

For mixed-state TOs that arise from decohered pure-state Abelian TOs [e.g., those in Eq.~\eqref{eq:rho}], Cai and Cheng calculated lower bounds for TEE and TE negativity that depend on the premodular and modular anyon theories, respectively~\cite{cai2026entanglementnegativitydecoheredtopological}; there, they used field-theoretic techniques on replicated systems. In contrast, our exact replica-free calculations suggest that TEF, co(QCMI), and TSQE may only capture the modular component. It would be appealing to prove such a universal result.

The fermionic states $\rho_f$ and the classical loop gas $\rho_Z$ share many TE measures, despite being mixed-state LRE and SRE, respectively. Concretely, they both have nonzero TEE and vanishing TEF, co(QCMI), and TSQE. However, we expect them to be in different mixed-state phases because LRE and anomalies are present (or absent).  The TE negativity distinguishes these states~\footnote{The TE negativity of $\rho_f$ is $\tfrac{1}{2}\log 2$ or $\log 2$, depending on the subsystems used to extract it~\cite{PRXQuantum.6.010314}, whereas it vanishes for $\rho_Z$ because it is fully separable.}; however, while nonzero for the FDTC, TE negativity depends on subsystem choices~\cite{PRXQuantum.6.010314}, is unstable to weak local perturbations~\cite{rogerEtal}, and it is not believed to be a universal TE measure. It is therefore desirable to find universal TE measures that account not only for the (pre)modular anyon theory, but crucially also for their anomalies.

Finally, the FDTC state is reminiscent of the $E_8$ state~\cite{Kitaev_2006}, which is also (pure-state) LRE, and has a vanishing TE marker---it has zero TEE. However, the $E_8$ state does not have bulk emergent anyon excitations, and it is invertible, i.e., one can obtain it from a product state using a local quantum channel~\cite{E8inv}. While the FDTC state is not invertible, it is tempting to ask: Is it trivial with respect to some class of local quantum operations?

\textbf{\textit{Acknowledgments}}---We would like to thank the Isaac Newton Institute for Mathematical Sciences, Cambridge, for support and hospitality during the programme Mathematics of many-body entanglement, where work on this paper was undertaken. This work was supported by EPSRC grant EP/Z000580/1 and UKRI FLF grant
MR/Z000297/1. 

\textbf{\textit{AI statement}}---We acknowledge the use of Anthropic models Opus 5 and 5.5 to find a related example of a state with FDTC symmetries but zero TEE, and to refine the cited references. We take full responsibility for the results presented in this work.

\newpage
\begin{onecolumngrid}
\begin{center}
    \textbf{{\fontsize{11}{11}\selectfont End Matter}}
\end{center}
\medskip
\end{onecolumngrid}
\appendix
\begin{twocolumngrid}

\textbf{\textit{Appendix A: Proof of Theorem~\ref{thm:coQCMI}}}---Here, we prove that the FDTC has vanishing co(QCMI), similar to its TEF and TSQE. We expect that the same proof idea works for the general class of 2D mixed-state topologically ordered states with a strong self-anomalous one-form symmetry [Eq.~\eqref{eq:rho}]. Before proving this, let us recall the definition of co(QCMI) as the pure-state convex-roof extension of the TEE~\cite{coQCMI}

\begin{align}
    {\rm co(QCMI)}_\rho \coloneqq \frac{1}{2} \underset{\{p_i, \ket{\psi_i} \}}{\min} \sum_i p_i I(A:C\vert B)_{\ket{\psi_i}}, \label{eq:coQCMIapp}
\end{align}with subsystems $A, B,$ and $C$ chosen using the Levin-Wen partitioning (see Fig.~\ref{fig:LWs}), and where the minimum is over convex sum decompositions $\rho = \sum_i p_i \ketbra{\psi_i}{\psi_i}$ with $p_i \geq0$, $\sum_i p_i=1$.

The main idea of our proof is to express the density matrix $\rho_f$ [Eq.~\eqref{eq:rho}] of the FDTC as the uniform mixture of the states $\ket{\psi_{\lambda, \sigma}}$ with vanishing TEE $\gamma(\ket{\psi_{\lambda, \sigma}}) = 0$ for all $\lambda$ and $ \sigma$, where ${\cal N} >0$ is a normalization, 
\begin{align}
    \rho_f = {\cal N}^{-1} \sum_{\lambda,\sigma}\ketbra{\psi_{\lambda, \sigma}}{\psi_{\lambda, \sigma}}.
\end{align}

We now explicitly construct such a family of states starting from two decorated fermion string operators similar to that from the proof of Theorem~\ref{thm:TEF}. In particular, $\ket{\psi_{\lambda,\sigma}}$ are pure stabilizer states on $n$ qubits, whose stabilizer generators are given by (up to sign dependencies set by $\lambda$ and $\sigma$) [cf. Fig.~\ref{fig:coQCMI}] 
\begin{align}
    \{F_p \}, F_*, F'_*, BB_*, BB'_*, \{ B_p\}, \bar{Z}_1, \bar{Z}_2.
\end{align}Here, $\{F_p \}$ are the fermion loop-plaquette operators; $F_*$ ($F'_*$) is a decorated fermion string operator connecting the components of subsystem $B$ ($D$) through subsystem $A$ ($C$); $BB_*$ ($BB'_*$) is the product of two $Z$-plaquette operators $B_p$ placed near the ends of the decorated fermion string operators $F_*$ ($F'_*$), $Z$-plaquettes which individually anticommute with $F_*$ ($F'_*$); $\{B_p \}$ are the $Z$-plaquette operators that individually commute with $F_*$ and $F'_*$; $\bar{Z}_1$ and $\bar{Z}_2$ are two ``logical'' operators that are products of Pauli $Z$ operators along the two noncontractible cycles on the torus. We have $\psi_{\lambda, \sigma} = \ketbra{\psi_{\lambda, \sigma}}{\psi_{\lambda, \sigma}}$ with 
\begin{align}
     \psi_{\lambda, \sigma} = \frac{1}{2^n} &\Big[ \prod_p (\id + F_p)\Big] (\id + \lambda_0 F_*) (\id + \lambda_1 F'_*) \\
    & \times (\id + \sigma_* BB_*) (\id + \sigma'_* BB'_*) \nonumber \\ \nonumber
    & \times \Big[ \prod_p (\id + \sigma_p B_p)\Big] (\id + \bar{\sigma}_1 \bar{Z}_1) (\id + \bar{\sigma}_2 \bar{Z}_2), 
\end{align}where $\lambda_{0,1}, \sigma_*^{(')}, \sigma_p, \bar{\sigma}_{1,2} = \pm 1$. Hence, $\gamma(\ket{\psi_{\lambda, \sigma}})$ is independent of $\lambda$ and $\sigma$. The normalization $\cal N$ is thus the number of such combinations ${\cal N} = 2^{n-n_F}$, where $n_F$ is the number of linearly independent $F_p$ operators.

\begin{figure}[tp]
    \centering
    \includegraphics[width=0.4\linewidth]{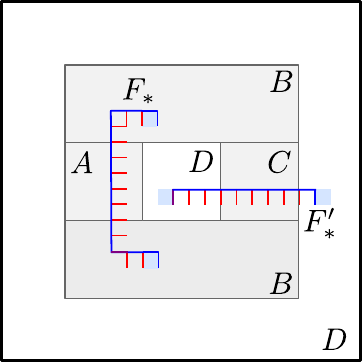}
    \caption{Decorated fermion string operators $F_*$ and $F'_*$ used to proved that the co(QCMI) of the 2D fermion-decohered toric code is zero, with subsystems $A, B, C$, and $D$. Pauli $X, Y,$ and $Z$ are red, purple, and blue edges. $B_p$ plaquette operators that individually anticommute with $F_*$ and $F'_*$ come in pairs and are shown as shaded blue squares. The $BB_*$ and $BB'_*$ operators are the products of each such paired $B_p$ operators.}
    \label{fig:coQCMI}
\end{figure}

It remains to show that the TEE vanishes $\gamma(\ket{\psi_{\lambda, \sigma}})$. To show this, we consider the subsystem entropies $S(AB), S(BC), S(B)$ and $S(ABC)$. Since $\ket{\psi_{\lambda, \sigma}}$ is a stabilizer state, it is useful to focus on the generator set surviving the partial trace for each subsystem of interest. In fact, for the Levin-Wen TEE calculation, the contributions arising from $F_p$ and $B_p$ operators that are individually fully supported in subsystem $ABC$ cancel
out; hence, it suffices to count the other surviving stabilizer generators. For subsystem $AB$, these are $F_*$ and $BB_*$; for subsystem $BC$, we have $F(\ell) F_*$ and $BB_*$, where $F(\ell)$ is a fermion loop noncontractible within the annulus $ABC$; for subsystem $B$, only $BB_*$ survives; finally, for subsystem $ABC$, we find $F_*$, $BB_*$, and $F(\ell)$. Note that there is no analog of $F(\ell)$ formed as a product of elementary loop operators $B_p$ because, if all $Z$-loops in one of the two simply connected subregions of subsystem $D$ are considered, then we have to necessarily include $BB'_*$ in the product, which also has support in the other simply connected subregion of $D$. Similar to Eq.~\eqref{eq:TEE0}, it thus follows that $\gamma(\ket{\psi_{\lambda, \sigma}}) = 0$, concluding the proof.

\textbf{\textit{Appendix B: Proof of Eq.~\eqref{eq:TSQE<TEF}}}---In this Appendix, we prove that the topological entanglement of formation (TEF) $\gamma_{\rm F}$ from Eq.~\eqref{eq:TEF} upper bounds the topological squashed entanglement (TSQE) $\gamma_{\rm sq}$ from Eq.~\eqref{eq:TSQE}, thereby supporting Eq.~\eqref{eq:TSQE<TEF} from the main text. This bound complements the bounds between the pure-state convex-roof extension of the quantum conditional mutual information co(QCMI) and TEF (i.e., $\gamma_{\rm F} \leq {\rm co(QCMI)}$, cf.~\cite{coQCMI,lessa2025higherformanomalylongrangeentanglement}), and TSQE (i.e., $\gamma_{\rm sq} \leq {\rm co(QCMI)}$, cf.~\cite{das2026hystereticsquashedentanglementmanybody}). The final hierarchy of bounds, as we next show, is 
\begin{align}
    \gamma_{\rm sq}(A:C|B)_{\rho} \leq \gamma_{\rm F} (\rho) \leq {\rm co(QCMI)}_\rho, \label{eq:sq<F<co}
\end{align}with subsystems $A, B,$ and $C$ chosen using the Levin-Wen partitioning (see Fig.~\ref{fig:LWs}). 

We now prove the first inequality in Eq.~\eqref{eq:sq<F<co}, which is the novel bound we provide. The second inequality in Eq.~\eqref{eq:sq<F<co} follows trivially from the definitions of TEF and co(QCMI), whereas a related inequality $\gamma_{\rm sq} \leq {\rm co(QCMI)}$ was derived in Ref.~\cite{das2026hystereticsquashedentanglementmanybody}. 

Denote one of the optimal mixed-state decompositions for Eq.~\eqref{eq:TEF} by $\{ p_i, \phi_i \}$, i.e., one that attains the minimum with $\tfrac{1}{2}\sum_i p_i I(A:C|B)_{\phi_i} = \gamma_{\rm F} (\rho)$ with $\sum_i p_i \phi_i = \rho$. We now consider an extension $\Phi_{SE}$ of $\rho$ defined as 
\begin{align}
    \Phi_{SE} = \sum_i p_i \phi_{i,S} \otimes \ketbra{i}{i}_E,
\end{align}with orthonormal states $\braket{i}{j}_E = \delta_{ij}$ of a sufficiently large environment $E$, which clearly satisfies $\Tr_E \Phi_{SE} = \rho$. The ansatz $\Phi_{SE}$ spans a subset of all extensions $\Psi_{SE}$; note that environments of other dimensions may also be~considered. Hence, by definition [Eq.~\eqref{eq:TSQE}], we have $\gamma_{\rm sq}(\rho) \leq \tfrac{1}{2}I(A:C|BE)_\Phi$. We next calculate 
\begin{align}
    I(A:C|BE)_\Phi =& \ S(ABE)_\Phi + S(BCE)_\Phi \\
    & - S(BE)_\Phi - S(ABCE)_\Phi. \nonumber
\end{align}Consider the entropy 
\begin{align}
    \hspace{-1em} S(ABE)_\Phi &= S_{ABE}\left(\sum_i p_i \phi_{i,AB} \otimes \ketbra{i}{i}_E \right) \\
    &= \sum_i p_i S_{ABE}\left(\phi_{i,AB} \otimes \ketbra{i}{i}_E  \right) + H(\{p_i \}) \label{eq:orthogS}\\
    &= \sum_i p_i S_{AB}(\phi_{i,AB}) + H(\{p_i \}),
\end{align}where in Eq.~\eqref{eq:orthogS} we used the equality case in Holevo's theorem~\cite{Wilde2017} since the states $\phi_{i,AB} \otimes \ketbra{i}{i}_E$ have orthogonal supports due to $\ket{i}_E$, and $H(\{p_i \})$ is the Shannon entropy of the probability distribution $\{p_i \}$. We similarly find that 
    $S(R)_\Phi = \sum_i p_i S_{R}(\phi_{i,R}) + H(\{p_i \}),$ %
for regions $R \in \{ BCE, BE, ABCE \}.$
Putting these entropies together, we find $I(A:C|BE)_\Phi = 2 \gamma_{\rm F}(\rho) \implies \gamma_{\rm sq} \leq \gamma_{\rm F}$.

\textbf{\textit{Appendix C: Insecure quantum communication}}---In this Appendix, we interpret the vanishing TSQE through a quantum communication protocol called the conditional quantum one-time pad~\cite{sharma_conditional_2020}, finding that using the FDTC and FDHM states is insecure in the presence of a well-informed eavesdropper.

The TEE and TSQE [Eqs.~\eqref{eq:TEEqcmi} and~\eqref{eq:TSQE}] have an operational meaning within a quantum communication protocol because they are proportional to a QCMI~\cite{sharma_conditional_2020, gangwar_squashed_2025, das2026hystereticsquashedentanglementmanybody}. In a setting called the conditional quantum one-time pad, Ref.~\cite{sharma_conditional_2020} showed that the QCMI is the (asymptotic) optimal rate $\tilde{R}$ at which a private message can be communicated. In this setting, Alice wants to communicate a private message to Charlie in the presence of an eavesdropper Bob, who has partially corrupted Charlie's lab. The communication protocol is as follows: Alice sends her state to Charlie, who has access to $\rho_{ABC}$, while Bob has only $\rho_{AB}$; then Charlie and Bob each try to decode Alice's message. The optimal rate is $\tilde{R} = I(A:C|B)_\rho$. If $I(A:C|B)_\rho = 0$, the message is not private, and there exists a channel ${\cal R}_{B \to BC}$ that Bob can use to reconstruct the entire state ${\cal R}_{B \to BC}(\rho_{AB}) = \rho_{ABC}$. Conversely, if $I(A:C|B)_\rho > 0$, the communication is (partly) secure.

We now interpret the nonzero TEE $\gamma(\rho_f) = \tfrac{1}{2}\log2$ and vanishing TSQE $\gamma_{\rm sq}(\rho_f) = 0$ through this quantum communication lens. We choose the subsystems $A, B,$ and $C$ according to the Levin-Wen scheme [Fig.~\ref{fig:LWs}]. The nonzero TEE means $I(A:C|B)_\rho = \log2$, implying that Alice and Charlie can communicate securely with respect to Bob; however, they can only transmit information encoded in a single classical bit. If Bob cooperates with another ``knowledgeable'' eavesdropper Eve such that the extended state $\Psi_{SE}$ attains the optimal value for TSQE with $I(A:C|BE)_\Psi = 0$, the communication is insecure. In other words, Bob cannot learn alone the correlations between the systems of Alice and Charlie; however, if Bob talks to Eve, who could, for example, hold the ancillas used to fermion-decohere the toric code, then they may together learn these correlations. 

\textbf{\textit{Appendix D: Fermion-decohered honeycomb model}}---In this Appendix, we briefly discuss another 2D model with intrinsically-mixed TO but vanishing TEF and TSQE. We dub this the fermion-decohered honeycomb model (FDHM), which appeared in Refs.~\cite{PRXQuantum.6.010314, yoshidaPRX}. 

Similar to the FDTC, the FDHM has fermion plaquette $F_p$ and string $f_j$ operators shown in Fig.~\ref{fig:FDHM}(a). The FDHM state $\rho_f = 2^{-n} \prod_p (\id + F_p)$ can arise from incoherently proliferating fermions via $f_j$ in the zero-flux ($F_p = +1$ eigenvalues $\forall p$) sector ground state of the Kitaev honeycomb model $H_{\rm Kitaev} = -\sum_{j} J_{\alpha_j} f_j$ with $\alpha_j=x,y,z$ and $J_\alpha>0$~\cite{Kitaev_2006}. The fermion string operators $F(\tau)$ and $F(\sigma)$, for paths $\tau$ and $\sigma$ [cf. Fig.~\ref{fig:FDHM}(b)], obey the T-junction identity, thereby stressing the fermionic self-statistics. The mixed-state LRE of this model thus follows and is analogous to that of the FDTC~\cite{PRXQuantum.6.010314, yoshidaPRX}.

To prove that the TEF and TSQE of the FDHM are zero, one proceeds as in the FDTC case. The only difference is that the $F_*$ operator is a fermion string operator that does \textit{not} need to be decorated at its endpoints; this is because $[F_p, f_j] =0, \, \forall p,j$ for the FDHM unlike the FDTC [cf. Figs.~\ref{fig:LWs} and~\ref{fig:FDHM}(c)]. Having defined $F_*$, the analogues of Theorems~\ref{thm:TEF} and~\ref{thm:TSQE} follow. We expect the analog of Theorem~\ref{thm:coQCMI}, i.e., vanishing co(QCMI) to also~hold.

\begin{figure}[bp]
    \centering
    \includegraphics[width=\linewidth]{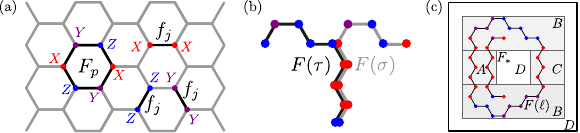}
    \caption{(a): Fermion-decohered honeycomb model (FDHM) with plaquette operators $F_p$, and qubits on the vertices of the graph. $F_p$ are fermion loops constructed from fermion string operators $f_j$, where $f_j$ depends on the three possible edge orientations. Pauli $X, Y,$ and $Z$ operators are red, purple, and blue. (b): Fermionic T-junction identity for fermion string operators $F(\tau)$ (solid) and $F(\sigma)$ (shaded) with $F(\tau)F(\sigma) = e^{i\theta} F(\sigma) F(\tau)$ and $e^{i\theta} = -1$. (c): $F_*$ string operator for a Levin-Wen partition with subsystems $A, B, C$, and~$D$.}
    \label{fig:FDHM}
\end{figure}

\end{twocolumngrid}

\end{document}